\documentclass[aps,prb,reprint,superscriptaddress,longbibliography,amsmath,amssymb,floatfix]{revtex4-2}

\usepackage[utf8]{inputenc}
\usepackage{graphicx}
\usepackage{bm}
\usepackage[colorlinks=true,linkcolor=blue,citecolor=blue,urlcolor=blue]{hyperref}

\newcommand{\nm}{\,\mathrm{nm}}
\newcommand{\tbg}{t_{\mathrm{bg}}}
\newcommand{\rbg}{r_{\mathrm{bg}}}

\begin{document}

\title{Gap bound states in the continuum: Squeezing the near field and shaping the far field}

\author{Yuhao Wang}
\affiliation{School of Electrical and Electronic Engineering, Nanyang Technological University, Singapore 639798}
\affiliation{Institute of Materials Research and Engineering, Agency for Science Technology and Research (A*STAR), 2 Fusionopolis Way, Singapore 138634}
\affiliation{CNRS-International-NTU-Thales Research Alliance (CINTRA), IRL 3288, Singapore 637553}

\author{Zhiyi Yuan}
\affiliation{School of Electrical and Electronic Engineering, Nanyang Technological University, Singapore 639798}
\affiliation{Institute of Materials Research and Engineering, Agency for Science Technology and Research (A*STAR), 2 Fusionopolis Way, Singapore 138634}
\affiliation{CNRS-International-NTU-Thales Research Alliance (CINTRA), IRL 3288, Singapore 637553}

\author{Hai Son Nguyen}
\email{hai-son.nguyen@ec-lyon.fr}
\affiliation{CNRS-International-NTU-Thales Research Alliance (CINTRA), IRL 3288, Singapore 637553}
\affiliation{Ecole Centrale de Lyon, INSA Lyon, Universit\'e Claude Bernard Lyon 1, CPE Lyon, CNRS, INL, UMR5270, 69130 Ecully, France}
\affiliation{Institut Universitaire de France (IUF), F-75231 Paris, France}

\author{Cuong Dang}
\email{hcdang@ntu.edu.sg}
\affiliation{School of Electrical and Electronic Engineering, Nanyang Technological University, Singapore 639798}
\affiliation{CNRS-International-NTU-Thales Research Alliance (CINTRA), IRL 3288, Singapore 637553}

\author{Son Tung Ha}
\email{ha\_son\_tung@imre.a-star.edu.sg}
\affiliation{Institute of Materials Research and Engineering, Agency for Science Technology and Research (A*STAR), 2 Fusionopolis Way, Singapore 138634}

\begin{abstract}
Gap antennas confine light to deep-subwavelength volumes but leak radiation, whereas bound states in the continuum (BICs) in dielectric metasurfaces store light with almost no radiative loss but spread their field over the whole unit cell. Here we introduce gap bound states in the continuum (gap-BICs), a class of BIC resonances that bridges these two regimes: a nanoscale gap cut symmetrically through each resonator preserves the symmetry-protected BIC while drawing its field into the low-index gap. The mode volume shrinks fivefold, and the Purcell enhancement reaches about 270. Breaking the symmetry of the gap adds an in-plane dipole whose phase, locked by the remaining symmetry, programs the far field, yielding circularly polarized states, an accidental BIC, or quasi-unidirectional radiation. Gap-BICs thus open a loss-free dielectric route to nanoscale light sources whose emission is both strongly enhanced and shaped by design.
\end{abstract}

\maketitle

\section{Introduction}
\label{sec:intro}

Achieving strong light--matter interaction at the nanoscale requires optical modes that simultaneously exhibit ultrasmall mode volumes and high quality ($Q$) factors~\cite{Krasnok2015,Akselrod2014,Noda2007,Kan2023,Liu2015,Mueller2020,Ma2023}. Such a combination is essential for enhancing spontaneous emission~\cite{Noda2007}, strengthening nonlinear optical processes~\cite{Koshelev2020,Carletti2018}, and improving the sensitivity of optical sensors~\cite{Lee2025}. This objective has driven extensive research into resonant structures that confine light far below the diffraction limit.

Conventional gap antennas, either plasmonic~\cite{Kern2012,Epstein2020,Oulton2009,Maier2006,Chikkaraddy2016,Khurgin2015a,Caillas2026} or dielectric~\cite{Hu2016,Colom2022,Rybin2017,Albrechtsen2022,Gan2015,Choi2017,Ouyang2024,Vidal2024,Patri2021}, are among the most effective platforms for deep-subwavelength field confinement. In plasmonic gap antennas, extreme localization arises from surface plasmon resonances, but Ohmic losses strongly limit the $Q$ factor and the achievable Purcell enhancement~\cite{Khurgin2015b}. Dielectric gap antennas avoid metallic losses, yet their resonances typically suffer from significant radiation leakage. Because these systems are governed by local resonances, their radiation characteristics, such as directionality and polarization, are also largely fixed by geometry, offering limited degrees of freedom for independent control~\cite{Hu2016,Albrechtsen2022,Ouyang2024,Vidal2024,Patri2021}.

In contrast, dielectric metasurfaces supporting bound states in the continuum (BICs) exploit collective far-field interference to suppress radiation loss~\cite{Hsu2016,Joseph2021,Bogdanov2019}. Originating from symmetry protection or from destructive interference between radiation channels, BICs exhibit theoretically infinite $Q$ factors, which makes them attractive for low-threshold lasing~\cite{Kodigala2017,Hwang2021}, enhanced nonlinear optics~\cite{Carletti2018,Koshelev2019} and quantum light sources~\cite{Do2024,Wang2019,Azzam2021}. However, as collective modes extending over the unit cell, conventional BICs generally possess relatively large mode volumes, which limits the enhancement of light--matter interaction despite their ultrahigh $Q$ factors~\cite{Cheng2022,Wu2023,Chen2022}.

In this work, we introduce gap bound states in the continuum (gap-BICs), a class of BIC resonances that bridges local gap antennas and collective BIC metasurfaces~\cite{Iwanaga2024,Hu2025,Eng2026,Yang2022,Algorri2021,Algorri2024,Kalinic2023,Nousios2025}. The central idea is to engineer a nanoscale gap directly within the unit cell of a BIC metasurface, so that the electromagnetic energy of the BIC is extracted from the high-index resonator and confined within a deep-subwavelength, low-index gap. While nanogap-enhanced resonances and slotted quasi-BIC metasurfaces have been reported~\cite{Hu2025,Eng2026,Yang2022,Algorri2024,Kalinic2023,Nousios2025}, including silicon slot metasurfaces in which the slot itself forms the BIC resonator~\cite{Algorri2021}, here the gap is introduced symmetrically, so that the BIC remains symmetry protected, and its orientation selects which dipolar mode is confined; symmetry breaking is then applied separately, to control the far field. As a result, gap-BICs inherit the ultrahigh $Q$ of conventional BICs while achieving strongly reduced mode volumes, without metallic loss or additional scattering channels.

Controlled symmetry breaking of the gap then tailors the far field while preserving strong gap localization. In both routes considered here, the perturbation adds an in-plane electric dipole to the BIC, and its phase relative to the BIC multipole, locked by the symmetry that remains, sets the far field: displacing a vertical gap yields circularly polarized states and an accidental BIC, whereas sliding the upper half of a horizontal gap yields quasi-unidirectional guided resonances (quasi-UGRs) with different textures on the two sides~\cite{Kang2025,Ji2025}, whose contrast reaches the bound set by the background transmission of the slab~\cite{Zhou2016}. This combination of tight confinement, high $Q$ and symmetry-tunable radiation makes gap-BIC metasurfaces a promising dielectric platform for enhanced light--matter interaction.

\section{Gap-BICs and their modal selectivity}
\label{sec:concept}

\begin{figure*}[t]
  \centering
  \includegraphics[width=\textwidth]{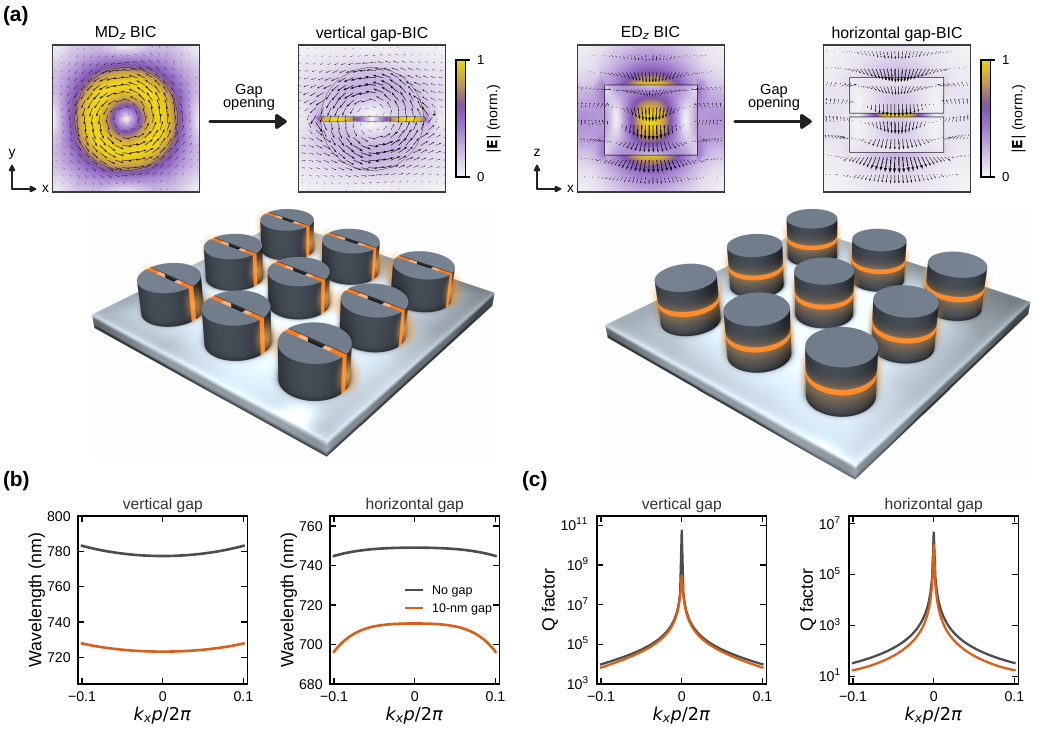}
  \caption{Gap-BIC concept. (a) Electric field of the out-of-plane magnetic-dipole (MD$_z$) and electric-dipole (ED$_z$) BICs before and after opening a 10-nm gap (arrows, field direction), and the vertical-gap (split pillar, left) and horizontal-gap (bilayer, right) metasurfaces; orange, gap hot spots. (b) Resonance wavelength and (c) radiative $Q$ along $k_x$ without a gap and with a 10-nm gap; $Q$ diverges at $\Gamma$ in all cases.}
  \label{fig:concept}
\end{figure*}

We start from a standard all-dielectric metasurface of hydrogenated amorphous silicon (a-Si:H, $n_{\mathrm{Si}} = 3.66$, nearly transparent above $\approx 700\nm$) pillars embedded in SiO$_2$ ($n_{\mathrm{SiO}_2} = 1.46$). Numerical details and the effect of residual absorption are given in Sec.~S1 of the Supplemental Material~\cite{SM}; unless stated otherwise, the $Q$ factors are radiative, and wave vectors are given in units of $2\pi/p$, with $p$ the period. Owing to the $C_{2z}$ symmetry of the unit cell, the structure supports symmetry-protected BICs at the $\Gamma$ point, associated with out-of-plane electric-dipole (ED$_z$) and magnetic-dipole (MD$_z$) modes [Fig.~\ref{fig:concept}(a)]. The MD$_z$ BIC is realized with a single-layer pillar (height $h = 120\nm$, diameter $d = 220\nm$, $p = 320\nm$), and the ED$_z$ BIC with a bilayer pillar (two stacked layers of $h = 90\nm$; $d = 240\nm$; $p = 390\nm$). The MD$_z$ mode has predominantly in-plane electric fields circulating around the pillar center, whereas the near field of the ED$_z$ mode is dominated by $E_z$, with a pronounced antinode at the pillar mid-plane.

Based on these two BIC modes, we introduce a nanoscale gap into the resonator [Fig.~\ref{fig:concept}(a)]: (i) a vertical gap, which cuts the pillar into two laterally separated halves, and (ii) a horizontal gap, which splits it into two vertically stacked halves. In both cases, the gap acts as a slot that enhances only the electric-field component perpendicular to its interfaces. Continuity of the normal displacement imposes $\varepsilon_{\mathrm{Si}} E_{\perp}^{(\mathrm{Si})} = \varepsilon_{\mathrm{gap}} E_{\perp}^{(\mathrm{gap})}$, so that a low-index gap raises the normal field by $\varepsilon_{\mathrm{Si}}/\varepsilon_{\mathrm{gap}}$, a factor ultimately bounded by the index contrast available among transparent materials~\cite{Shim2021}.

This slot effect makes the gap orientation a modal selector. A vertical gap enhances the in-plane field associated with the circulating displacement current of the MD$_z$ mode, leading to pronounced localization in the gap, whereas the ED$_z$ mode, with $E_z$ tangential to a vertical interface, remains comparatively unaffected. Conversely, a horizontal gap enhances $E_z$; since the ED$_z$ BIC has a strong $E_z$ antinode near the mid-plane, the mode is pulled into the gap, whereas the circulating in-plane field of the MD$_z$ BIC is tangential to a horizontal interface and experiences no slot enhancement. As expected, no comparable localization occurs in these ``cross'' configurations (Sec.~S2 of the Supplemental Material~\cite{SM}).

As a proof of principle, we fix the gap width to 10~nm and compare the two orientations. Figures~\ref{fig:concept}(b) and \ref{fig:concept}(c) show the band dispersion and $Q$ factor of the gap modes together with those of the gap-free BICs. In both cases, $Q$ diverges at $\Gamma$, confirming that the symmetry-protected BIC survives when the gap is introduced symmetrically, even though the resonance blueshifts by $\approx 54\nm$ (vertical) and $\approx 39\nm$ (horizontal). In contrast, the near field is profoundly modified. For the MD$_z$ mode, a 10-nm vertical gap produces two intense hot spots at the ends of the gap, where the circulating field is normal to the gap interface. For the ED$_z$ mode, a horizontal gap pulls the dominant $E_z$ component out of the silicon and confines it inside the gap. These gap-engineered modes therefore combine ultrahigh $Q$ factors at $\Gamma$ with deep-subwavelength field concentration.

\section{Squeezing the near field}
\label{sec:near}

\begin{figure*}[t]
  \centering
  \includegraphics[width=\textwidth]{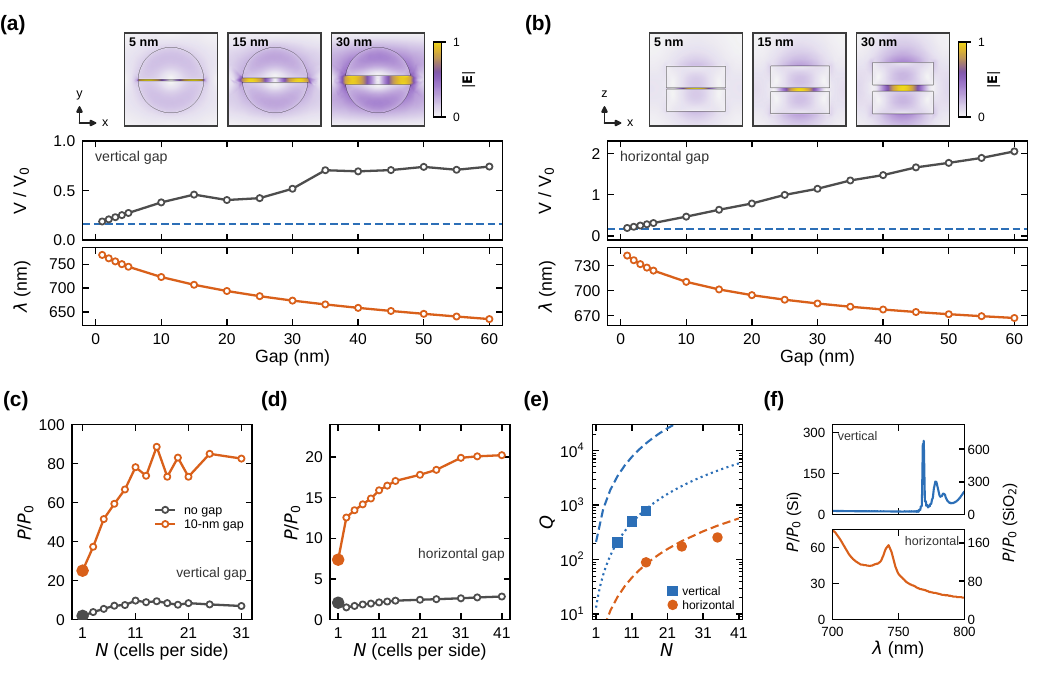}
  \caption{Near-field confinement and Purcell enhancement. (a), (b) Mode-volume factor $V/V_0$ and resonance wavelength versus gap width for the vertical (a) and horizontal (b) gaps; insets, field maps; dashed line, slot limit $\varepsilon_{\mathrm{gap}}/\varepsilon_{\mathrm{Si}} \approx 0.16$. (c), (d) Purcell enhancement $P/P_0$ versus array size $N$ ($N\times N$ cells; $N = 1$, single pillar, large symbols) without a gap and with a 10-nm gap: vertical gap, $y$ dipole in the gap $80\nm$ from the pillar center, near the hot spot (c); horizontal gap, $z$ dipole at the center (d). (e) $Q$ of the Purcell peaks from Lorentzian fits (symbols), radiative $Q$ of the lowest standing wave, $Q_{\mathrm{rad}}(k_{\min})$ (dashed), and $3.3(N+1)^2$ (dotted). (f) Spectra for an idealized 1-nm gap in silica, $N = 11$, normalized to bulk silicon (left axes) and to silica (right axes). Lossless materials; (c)--(f) are digitized from the solver output.}
  \label{fig:gapsize}
\end{figure*}

The gap compresses the field of the BIC into a deep-subwavelength, low-index region. We quantify this confinement by the mode volume, then evaluate its consequence for a dipole emitter placed in the gap.

\subsection{Gap size and mode volume}
\label{sec:gapsize}

We next vary the gap size for both orientations [Figs.~\ref{fig:gapsize}(a) and \ref{fig:gapsize}(b)]. As the gap widens, the resonance blueshifts owing to the decrease of the effective index, and the field, while still confined in the gap, occupies a larger volume (see also Sec.~S3 of the Supplemental Material~\cite{SM}). To quantify this trend, we use the mode-volume factor $V/V_0$, where $V_0 \propto \int \varepsilon |E|^2\, dV \big/ \max(\varepsilon |E|^2)$ is the mode volume of the BIC without a gap and $V$ is defined in the same way for the gap mode, both evaluated over one unit cell. For an extended metasurface mode, this per-cell volume is a figure of merit for the hot-spot confinement, not a quantity to insert into $Q/V$.

For a 1-nm gap, $V/V_0 \approx 0.19$ in both orientations, a fivefold reduction with respect to the original BIC. This value approaches a simple slot-effect limit: a vanishing gap at the field maximum contains a negligible fraction of the modal energy, while the continuity of $D_\perp$ raises the maximum of $\varepsilon|E|^2$ by $\varepsilon_{\mathrm{Si}}/\varepsilon_{\mathrm{gap}}$, so that $V/V_0 \rightarrow (n_{\mathrm{SiO}_2}/n_{\mathrm{Si}})^2 \approx 0.16$, or $\approx 0.075$ for an air gap. Beyond $\approx 25\nm$, the horizontal gap confines the field less than the original BIC, whereas the vertical gap keeps $V/V_0 < 1$ up to $60\nm$. In both orientations, the gap size thus tunes the field localization continuously, while the $Q$ factor remains ultrahigh thanks to symmetry protection.

The same slot effect makes the resonance highly sensitive to the gap width: the dispersive optomechanical coupling $g_{\mathrm{OM}}/2\pi = (\partial\omega/\partial g)/2\pi$ reaches 1.3 to 3.6~THz/nm, up to an order of magnitude above sliced photonic-crystal nanobeams~\cite{Leijssen2015}, and a symmetric breathing of the gap modulates the frequency without opening a radiation channel (Sec.~S5 of the Supplemental Material~\cite{SM}).

\subsection{Purcell enhancement}
\label{sec:purcell}

Moving the field maximum into the low-index gap makes the gap the natural location for quantum emitters. A previous study~\cite{Patri2021} has shown that a nanoscale gap in a single pillar can significantly enhance the Purcell factor. In our structures, the gap-BIC arises from the collective coupling of the gap resonances of individual pillars, adding a high $Q$ to the gap-induced confinement. To isolate the intrinsic Purcell enhancement of the gap-BIC, a dipole emitter is placed in a finite $N\times N$ metasurface, with and without a 10-nm gap, and its emitted power $P$ is computed; at the resonance wavelength, the dipole excites the intended collective mode (Fig.~S1 of the Supplemental Material~\cite{SM}). The Purcell factor $P/P_0$ is normalized to the power $P_0$ of the same dipole in homogeneous silicon for all configurations; normalizing to the host medium of the emitter would raise it by $n_{\mathrm{Si}}/n_{\mathrm{host}}$ ($\approx 2.5$ for SiO$_2$, $\approx 3.7$ for air), so our values are conservative.

Figures~\ref{fig:gapsize}(c) and \ref{fig:gapsize}(d) show $P/P_0$ versus $N$. For a single gapped pillar, a photonic gap antenna~\cite{Patri2021}, $P/P_0 = 25.0$ (vertical) and 7.4 (horizontal). In the array, $P/P_0$ rises to $80 \pm 6$ (vertical, $N = 11$ to 31) and 20.1 (horizontal, $N = 41$), and for $N \ge 3$ the gap multiplies the enhancement by 8 to 12 (vertical) and 7.2 to 8.4 (horizontal). The slot effect thus carries the single-emitter enhancement, and the collective resonance adds a factor of about three; the emitter couples to finite-array resonances with spectral $Q \le 800$, not to the BIC of the infinite lattice. The two arrays saturate differently [Fig.~\ref{fig:gapsize}(e)]: an $N\times N$ array samples the band at standing waves, and the $Q$ of the lowest one grows as $(N+1)^2$, so that $P/P_0$ saturates from $N \approx 11$ for the vertical gap but grows up to $N \approx 30$ to 40 for the horizontal gap (Sec.~S4 of the Supplemental Material~\cite{SM}).

Narrower gaps increase the enhancement further. For an idealized 1-nm gap in silica at $N = 11$, $P/P_0 \approx 270$ (vertical) and $\approx 60$ (horizontal) [Fig.~\ref{fig:gapsize}(f)]; replacing the cladding by air raises them to $\approx 3400$ and $\approx 900$. The vertical-gap value is dominated by the resonance ($Q \approx 510$), whereas in the horizontal gap about half comes from a broadband slot background. These are idealized limits of a lossless structure (Sec.~S4 of the Supplemental Material~\cite{SM}). Compared with single-pillar gap antennas~\cite{Patri2021}, the gap-BIC metasurface thus provides a significantly higher Purcell enhancement together with high-$Q$ collective resonances, which is attractive for low-threshold nanolasers, coherent light sources and nonlinear optical processes.

\section{Shaping the far field by symmetry breaking}
\label{sec:far}

\begin{figure*}[t]
  \centering
  \includegraphics[width=\textwidth]{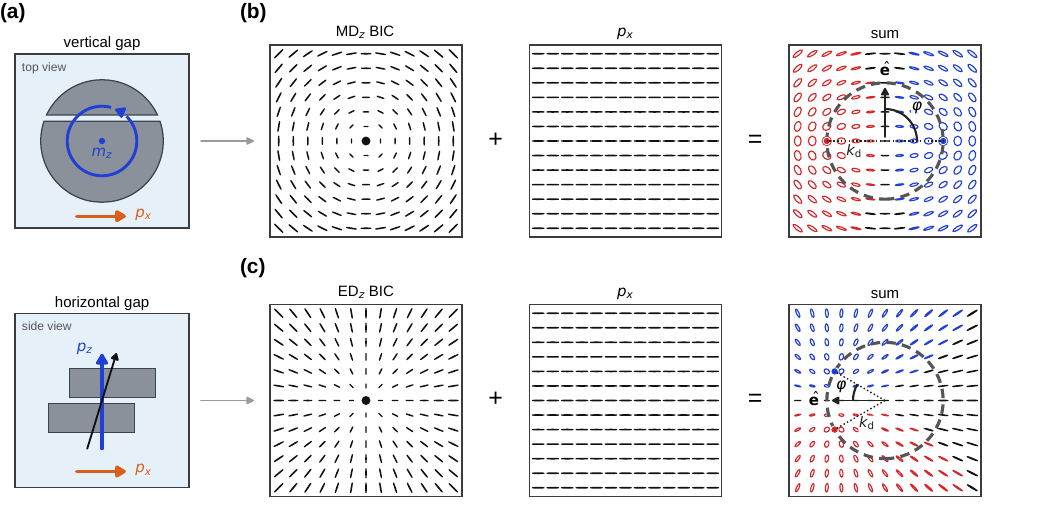}
  \caption{Far field of the perturbed gap-BICs. (a) Vertical gap (top view): displacing the gap along $y$ adds an in-plane electric dipole $p_x$ to the magnetic dipole $m_z$ of the MD$_z$ mode. Horizontal gap (side view): sliding the upper half along $x$ adds $p_x$ to the dipole $p_z$ of the ED$_z$ mode. (b), (c) Near $\Gamma$, the far-field polarization (ellipses; black, linear; red and blue, circular of opposite handedness) is the sum of the BIC vortex and the uniform field of $p_x$, Eq.~(\ref{eq:rule}): azimuthal vortex of MD$_z$ (b) and radial vortex of ED$_z$ (c). Arrow, direction $\hat{\mathbf{e}}$ in which the vortex opposes the dipole field; dashed circle, radius $k_{\mathrm{d}}$. The C-points (dots) lie on this circle at $\pm\varphi$ from $\hat{\mathbf{e}}$, Eq.~(\ref{eq:cpoints}): $\varphi = 90^\circ$ in the vertical gap; $\varphi$ is small in the horizontal gap (drawn for $30^\circ$). Panel (c) shows the upward channel; inversion gives the downward one.}
  \label{fig:rule}
\end{figure*}

Beyond confinement, symmetry breaking offers a second, independent way to control the far field without sacrificing the gap-induced localization. We first describe both perturbations with a single picture, then show that the remaining symmetry locks its only free parameter, and finally apply it to the vertical and to the horizontal gap.

\subsection{Steering chiral far fields and one-sided radiation from symmetry breaking}
\label{sec:rule}

We break the symmetry of the gap in two ways [Fig.~\ref{fig:rule}(a)]. In the vertical gap, we displace the gap by $\Delta_s$ along $y$. The structure keeps the mirrors $\sigma_x$ and $\sigma_z$ but loses $C_{2z}$. The circulating field of the MD$_z$ mode, which carries the magnetic dipole $m_z$, now meets different amounts of silicon on the two sides of the gap, and the mode acquires an in-plane electric dipole $p_x$. In the horizontal gap, we slide the upper half of the pillar by $\Delta_t$ along $x$. The structure loses $\sigma_z$, $\sigma_x$ and $C_{2z}$ but keeps inversion $\mathcal{I}$. The slide displaces the upper half of the vertical dipole $p_z$ of the ED$_z$ mode, which acquires an in-plane component $p_x \propto \Delta_t$; together they form a tilted dipole. Table~S1 of the Supplemental Material~\cite{SM} summarizes the symmetries.

In both cases the perturbation adds the same in-plane dipole to the out-of-plane multipole of the BIC, and the far field near $\Gamma$ is the sum of two simple textures [Figs.~\ref{fig:rule}(b) and \ref{fig:rule}(c)]. On each side of the slab, to linear order in $\mathbf{k}$ and in the perturbation, the far-field polarization vector reads
\begin{equation}
  \mathbf{c}(\mathbf{k}) \approx \mathbf{v}(\mathbf{k}) + \beta\,\hat{\mathbf{x}},
  \label{eq:rule}
\end{equation}
where $\mathbf{v}(\mathbf{k})$ is the polarization vortex of the BIC, taken isotropic and of unit amplitude, and $\beta$ is the field radiated by $p_x$ relative to it. The two modes have different vortices: azimuthal, $\mathbf{v} = (-k_y, k_x)$, for $m_z$ [Fig.~\ref{fig:rule}(b)] and radial, $\mathbf{v} = (k_x, k_y)$, for $p_z$ [Fig.~\ref{fig:rule}(c)]. The same expansion underlies earlier analyses of C-points split from BICs~\cite{Liu2019,Yoda2020,Zeng2021}. Along one direction $\hat{\mathbf{e}}$ the vortex points against the dipole field, and the two have equal magnitude at the distance $k_{\mathrm{d}} = |\beta|$ from $\Gamma$. Whether they cancel there depends on the phase $\varphi$ of $\beta$ relative to the vortex. For $\varphi = 0$ they cancel, the radiation on that side vanishes at $k_{\mathrm{d}}\hat{\mathbf{e}}$, and the light leaves from the other side. For $\varphi = 90^\circ$ they never cancel; instead they combine into circular polarization at two points of opposite handedness. In general the two C-points lie on the circle of radius $k_{\mathrm{d}}$ at $\pm\varphi$ from $\hat{\mathbf{e}}$, which is $\hat{\mathbf{y}}$ for the azimuthal vortex and $-\hat{\mathbf{x}}$ for the radial one:
\begin{equation}
  \mathbf{k}_C =
  \begin{cases}
    k_{\mathrm{d}}\,(\pm\sin\varphi,\ \cos\varphi), & \text{vertical gap},\\
    k_{\mathrm{d}}\,(-\cos\varphi,\ \pm\sin\varphi), & \text{horizontal gap}.
  \end{cases}
  \label{eq:cpoints}
\end{equation}
A single phase, $\varphi$, therefore determines the far field.

\subsection{Phase locking by the remaining symmetry}
\label{sec:lock}

This phase is not a free parameter: it is locked by the symmetry that the perturbation leaves intact. The displaced vertical gap keeps $\sigma_z$, so the mode radiates identically upward and downward, and the slab adds the same phase to the vortex and dipole terms. Only their intrinsic phase difference remains: $p_x$ comes from the polarization charges at the gap and $m_z$ from the circulating current, and in a lossless mode charges and currents oscillate a quarter period apart. The horizontal gap with a slide breaks $\sigma_z$. Here $p_z$ and $p_x$ both come from polarization charges and oscillate nearly in phase, as a tilted dipole that does not radiate along its own axis, so that one side of the slab is almost dark near $k_{\mathrm{d}}\hat{\mathbf{e}}$. Inversion relates the upward radiation at $\mathbf{k}$ to the downward radiation at $-\mathbf{k}$ but does not force the two terms to be exactly in phase: light reflected by the slab mixes the two sides and shifts $\varphi$ away from zero.

To make this precise, we use temporal coupled-mode theory for a single resonance of a lossless, reciprocal slab below the diffraction limit, with one port above and one below for each polarization. The outgoing waves are $\mathbf{s}_- = C\mathbf{s}_+ + \mathbf{d}\,a$, with $a$ the mode amplitude, $C$ the scattering matrix of the direct path and $\mathbf{d}$ the radiative couplings, which are the far-field amplitudes of Eq.~(\ref{eq:rule}): even in $\mathbf{k}$ for $p_x$ and odd for the vortex. Energy conservation and time reversal impose~\cite{Fan2003,Zhou2016}
\begin{equation}
  \mathbf{d}(\mathbf{k}) = -C(\mathbf{k})\,\mathbf{d}^*(-\mathbf{k}).
  \label{eq:tr}
\end{equation}
At leading order, $C$ is that of the symmetric structure at normal incidence, where the BIC is decoupled, so it describes only the nonresonant background of the patterned slab, with transmission $\tbg$ and reflection $\rbg$ at the resonance wavelength.

\textit{Vertical gap ($\sigma_z$).} The upward and downward couplings are equal up to a sign, and $C$ acts on each polarization $j$ as a single phase, $e^{\mathrm{i}\theta_j} = r_j \pm t_j$. Equation~(\ref{eq:tr}) then gives the even dipole term and the odd vortex amplitude the same background phase $\theta_x/2$, up to the factor $\mathrm{i}$ that comes from their opposite parity in $\mathbf{k}$: $\varphi = 90^\circ$ for every $\Delta_s$.

\textit{Horizontal gap ($\mathcal{I}$).} Along $k_y = 0$, where $\sigma_y$ leaves a single polarization, let $u = d_{\mathrm{up}}(k_x)$ and $v = d_{\mathrm{down}}(k_x)$. Inversion gives $d_{\mathrm{up}}(-k_x) = \epsilon v$ and $d_{\mathrm{down}}(-k_x) = \epsilon u$, with $\epsilon = \pm1$ the parity of the mode, and Eq.~(\ref{eq:tr}) becomes $u = -\epsilon(\tbg u^* + \rbg v^*)$ and $v = -\epsilon(\tbg v^* + \rbg u^*)$. Hence $|u|(1 - |\tbg|) \le |\rbg||v|$, which with $|\rbg|^2 = 1 - |\tbg|^2$ bounds the up-down asymmetry $F = (P_{\mathrm{up}} - P_{\mathrm{down}})/(P_{\mathrm{up}} + P_{\mathrm{down}})$ by $|F| \le |\tbg|$, as shown by Zhou \textit{et al.}~\cite{Zhou2016}. To find where the resonance lies with respect to this bound, we insert the leading-order amplitudes $u = A k_x + B\Delta_t$ and $v = \epsilon(-A k_x + B\Delta_t)$, which correspond to $\beta = (B/A)\Delta_t$. This gives $A = (\rbg - \epsilon\tbg)A^*$ and $B = -(\rbg + \epsilon\tbg)B^*$, and since $\rbg/\tbg$ is purely imaginary for a lossless slab with equal reflections on both sides, $e^{2\mathrm{i}\varphi} = (B/B^*)/(A/A^*) = (\epsilon|\tbg| + \mathrm{i}\rho)/(\epsilon|\tbg| - \mathrm{i}\rho)$, with $\rho$ real and $|\rho| = |\rbg|$. For the two gaps, therefore,
\begin{equation}
  \begin{cases}
    \varphi = 90^\circ, & \text{vertical gap},\\
    |\cos\varphi| = |\tbg|,\ \ |\sin\varphi| = |\rbg|, & \text{horizontal gap}.
  \end{cases}
  \label{eq:lock}
\end{equation}
Since $\tbg$ belongs to the symmetric structure, $|\cos\varphi|$ does not depend on $\Delta_t$ to first order, and a radiation zero, $\varphi = 0$, requires $\rbg = 0$, a single real condition. At $\mathbf{k} = 0$ the same relation fixes the phase of the dipole term, so the radiation at $\Gamma$ vanishes when a single real amplitude crosses zero. One structural parameter can therefore produce an accidental BIC, as we find below for the vertical gap; this follows from the same reality condition that makes BICs generic in symmetric slabs~\cite{Zhen2014}.

\subsection{Vertical gap: circularly polarized states and an accidental BIC}
\label{sec:abic}

\begin{figure*}[t]
  \centering
  \includegraphics[width=\textwidth]{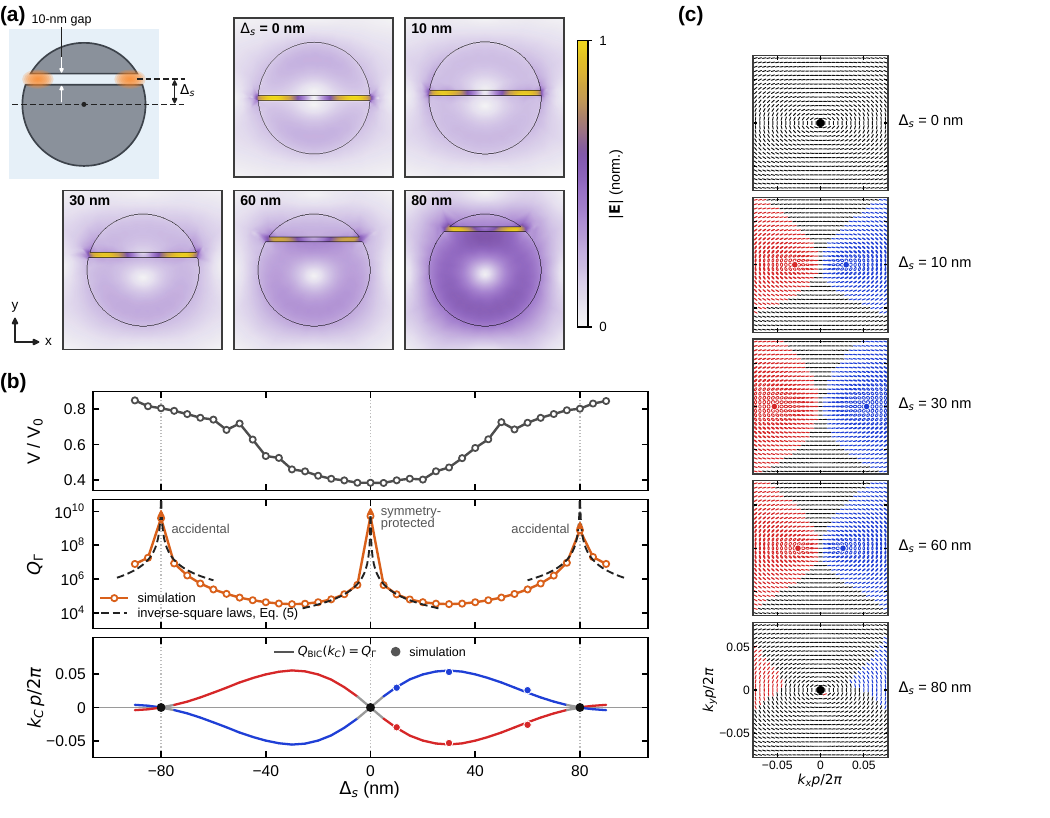}
  \caption{Displaced vertical gap. (a) Gap displaced by $\Delta_s$ along $y$ (top view; orange, hot spots) and field maps. (b) $V/V_0$; $Q_\Gamma$ with the inverse-square laws of Eq.~(\ref{eq:qds}) (dashed; arrows, values limited by numerical precision and by the 5-nm sampling); and positions $k_C$ of the two C-points on the $k_x$ axis: lines, prediction without free parameters from $Q_{\mathrm{BIC}}(k_C) = Q_\Gamma$; dots, simulated textures; black dots, vortex at $\Gamma$. Blue and red, opposite handedness, swapped at $\Delta_s = 0$ and $\pm\Delta_s^* = \pm80\nm$. (c) Far-field polarization for $\Delta_s = 0$, 10, 30, 60 and $80\nm$: the vortex (black dot) splits into two C-points on the $k_x$ axis that recombine at $\Delta_s^*$.}
  \label{fig:abic}
\end{figure*}

Figure~\ref{fig:abic} follows the displaced vertical gap, a perturbation related to the off-center holes used to tailor quasi-BIC radiation~\cite{Zhou2021}. $V/V_0$ grows steadily from its minimum at $\Delta_s = 0$, whereas the far field evolves nonmonotonically [Fig.~\ref{fig:abic}(b)]. $Q_\Gamma$ first drops to a minimum of $3.3\times10^4$ near $\Delta_s = 30\nm$ and then rises above $10^8$ at $\Delta_s^* = 80\nm$, a value limited by the 5-nm sampling, signaling an accidental BIC~\cite{Zeng2021,Kang2022}. In momentum space [Fig.~\ref{fig:abic}(c)], the vortex of charge $+1$ at $\Gamma$ splits into two C-points of charge $+1/2$~\cite{Liu2019,Yoda2020,Zeng2021}. They separate along $k_x$, are furthest apart near $\Delta_s = 30\nm$ and recombine at $\Gamma$ at $\Delta_s^*$.

Both features follow from the locked quadrature. With $\varphi = 90^\circ$ the dipole term and the azimuthal vortex never cancel, and Eq.~(\ref{eq:cpoints}) places the C-points on the $k_x$ axis at $k_C = \pm|\beta|$, although the gap is displaced along $y$. Fits of the textures confirm the quadrature, $\varphi = 89.6^\circ$, $89.9^\circ$ and $90.0^\circ$ for $\Delta_s = 10$, 30 and $60\nm$. Since $|\beta|^2$ sets $Q_\Gamma$ and the vortex sets the $Q$ of the symmetric BIC, $Q_{\mathrm{BIC}}(k_x) \propto k_x^{-2}$, the C-points sit where $Q_{\mathrm{BIC}}(k_C) = Q_\Gamma$. This criterion uses only the two $Q$ factors and predicts the C-point positions without free parameters over the whole range of $\Delta_s$ [Fig.~\ref{fig:abic}(b), lines], within 15\% of the textures. The mirror $\sigma_x$ maps the two C-points onto each other with reversed handedness, so the metasurface radiates left- and right-handed circularly polarized light at opposite angles, $3.9^\circ$, $7.0^\circ$ and $3.5^\circ$ in air.

At $\Gamma$ only the dipole radiates, so $Q_\Gamma \propto |\beta|^{-2}$. The amplitude $\beta$ is odd in $\Delta_s$. It vanishes at $\Delta_s = 0$ by symmetry and again at $\pm\Delta_s^*$, where the field moves into the larger segment of the pillar and compensates the dipole created by the gap; because the phase of $\beta$ is locked, this zero needs only one parameter. Near each zero $\beta$ is linear in the displacement, which gives
\begin{equation}
  Q_\Gamma \simeq
  \begin{cases}
    A_0/\Delta_s^{2}, & |\Delta_s| \ll \Delta_s^{*},\\
    A_{*}/(|\Delta_s| - \Delta_s^{*})^{2}, & |\Delta_s| \simeq \Delta_s^{*},
  \end{cases}
  \label{eq:qds}
\end{equation}
with $A_0 \approx 1.1$ to $1.25\times10^{7}\nm^2$ and $A_* \approx 3.1$ to $3.4\times10^{8}\nm^2$. The first law is that of weakly perturbed symmetry-protected BICs~\cite{Koshelev2018}. The ratio $A_*/A_0 \approx 27$, against 1/4 for the lowest-order odd form used for merging BICs~\cite{Jin2019,Kang2022}, shows that $\Delta_s$ is not a small parameter: $\Delta_s^*$ is about three quarters of the pillar radius, and the mode reshapes strongly over this range. As a result, the accidental BIC is far more tolerant to errors in the gap position than the symmetric one, but it requires $\sigma_z$, i.e., an index-matched cladding (Sec.~S6 of the Supplemental Material~\cite{SM}). Finally, $\sigma_x$ keeps the two C-points at opposite $k_x$, so they can meet only at $\Gamma$, which pins the accidental BIC there.

\subsection{Horizontal gap: quasi-unidirectional guided resonances and Janus polarization textures}
\label{sec:ugr}

\begin{figure*}[t]
  \centering
  \includegraphics[width=\textwidth]{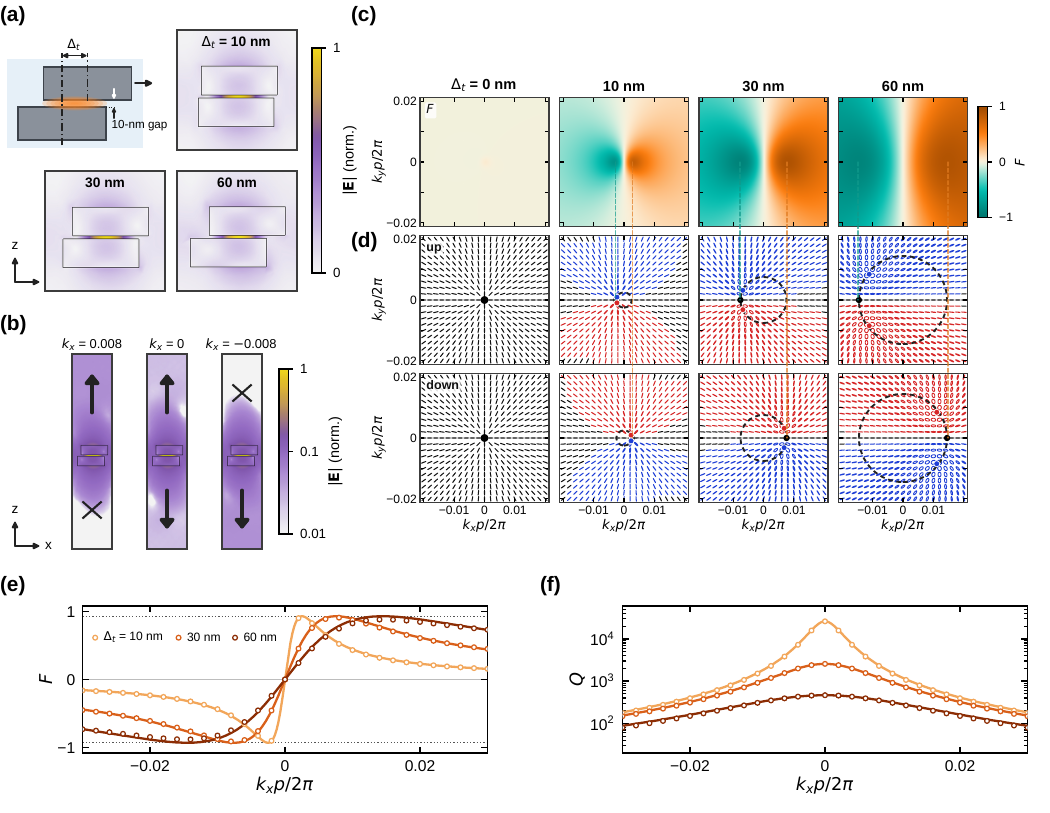}
  \caption{Horizontal gap with a slide $\Delta_t$ ($h = 90\nm$, 10-nm gap). (a) Upper layer shifted by $\Delta_t$ along $x$ (side view; orange, hot spot) and field maps. (b) Outgoing waves at $k_x = 0.008$, 0 and $-0.008$ ($\Delta_t = 30\nm$): balanced at $\Gamma$, one-sided at $\pm k_x$. (c) Asymmetry $F$ in momentum space; inversion imposes $F(\mathbf{k}) = -F(-\mathbf{k})$. (d) Upward and downward polarization textures (black, linear; red and blue, opposite handedness); red and blue dots, C-points of the fitted model; black dots, radiation minima of each channel at $\mp k_{\mathrm{UGR}}$; dashed circles, radius $k_{\mathrm{UGR}}$; vertical dashed lines, $k_x = \pm k_{\mathrm{UGR}}$. (e) $F(k_x)$ and (f) $Q(k_x)$ along $k_y = 0$: simulation (symbols) and Eq.~(\ref{eq:twoamp}) (lines) with $k_{\mathrm{UGR}}$ from the fit of the $F$ map, the simulated $Q_\Gamma$ of each slide, and a single $|\cos\varphi| = |\tbg| = 0.93$, the background transmission of the unperturbed design; dotted lines, $\pm|\tbg|$. The $k$ grid (0.002) under-resolves $\Delta_t = 10\nm$.}
  \label{fig:ugr}
\end{figure*}

Figure~\ref{fig:ugr} follows the horizontal gap with a slide. Similar offsets produce UGRs in bilayer metagratings~\cite{Zhuang2024} and sheared photonic-crystal slabs~\cite{Ji2025}; here the slide acts on a gap-confined mode. The BIC becomes a quasi-BIC with $Q_\Gamma = 2.61\times10^4$, 2567 and 466 for $\Delta_t = 10$, 30 and $60\nm$, while the mode remains concentrated in the gap. At $\Gamma$ the upward and downward radiation stay balanced. Away from it, the resonance radiates mainly upward for $k_x > 0$ and downward for $k_x < 0$ [Figs.~\ref{fig:ugr}(b) and \ref{fig:ugr}(c)], and $F(\mathbf{k}) = -F(-\mathbf{k})$ is imposed by inversion~\cite{Zhou2016}.

Along $k_y = 0$ only one polarization radiates ($\sigma_y$ is kept), and Eq.~(\ref{eq:rule}) for the upward channel reduces to $c_{\mathrm{up}} \approx k_x + \beta$, with $|\beta| = k_{\mathrm{UGR}} \propto \Delta_t$; inversion gives the downward channel, $c_{\mathrm{down}}(k_x) = \pm c_{\mathrm{up}}(-k_x)$. Hence
\begin{equation}
  F(k_x) = \cos\varphi\,\frac{2k_x k_{\mathrm{UGR}}}{k_x^2 + k_{\mathrm{UGR}}^2}, \qquad Q(k_x) = Q_\Gamma\,\frac{k_{\mathrm{UGR}}^2}{k_x^2 + k_{\mathrm{UGR}}^2}.
  \label{eq:twoamp}
\end{equation}
The maximum of Eq.~(\ref{eq:twoamp}), reached at $k_x = \pm k_{\mathrm{UGR}}$, is $|F|_{\max} = |\cos\varphi|$, and Eq.~(\ref{eq:lock}) then gives $|F|_{\max} = |\tbg|$: the locked phase reaches the bound of Zhou \textit{et al.}~\cite{Zhou2016}. Since $\tbg$ belongs to the unperturbed structure, a single value describes all slides. Numerical simulations of the symmetric metasurface give $|\tbg| = 0.93$ at its BIC wavelength, and with this value and $k_{\mathrm{UGR}} \approx 2.5\times10^{-4}\,\Delta_t/\mathrm{nm}$ from the $F$ maps, Eq.~(\ref{eq:twoamp}) reproduces $F(k_x)$ and $Q(k_x)$ for all slides [Figs.~\ref{fig:ugr}(e) and \ref{fig:ugr}(f)].

The resonance can therefore radiate almost entirely upward or downward, with an up/down power contrast $(1 + |F|)/(1 - |F|) \approx 20$ (13~dB) at emission angles of $0.26^\circ$, $0.79^\circ$ and $1.52^\circ$ in air; we call these resonances quasi-UGRs. Their $Q$ at maximal asymmetry, $Q(k_{\mathrm{UGR}}) = Q_\Gamma/2 \propto k_{\mathrm{UGR}}^{-2}$, sets a direct trade-off between emission angle and $Q$ (Sec.~S7 of the Supplemental Material~\cite{SM}). In two dimensions the textures follow Eq.~(\ref{eq:cpoints}) [Fig.~\ref{fig:ugr}(d)]. In each channel the vortex splits into two C-points of opposite handedness. They lie on the same circle of radius $k_{\mathrm{UGR}}$ as the quasi-UGR, but at nonzero $k_y$, seen from $\Gamma$ at $\pm\varphi$ from the radiation minimum: $\mathbf{k}_C = k_{\mathrm{UGR}}(-\cos\varphi, \pm\sin\varphi)$ for upward radiation, and, by inversion, $k_{\mathrm{UGR}}(\cos\varphi, \pm\sin\varphi)$ for downward radiation, so that the C-points of the two channels lie on opposite sides of $k_x = 0$. Fits of the textures place them $22^\circ$ and $25^\circ$ from the $k_x$ axis at $\Delta_t = 10$ and $30\nm$, within $1.5^\circ$ of $\varphi$. As $\Delta_t$ increases, $k_{\mathrm{UGR}} \propto \Delta_t$ grows at nearly constant $\varphi$, and the C-points of each side drift away from $k_x = 0$, but in opposite directions: toward negative $k_x$ for upward and toward positive $k_x$ for downward radiation [Fig.~\ref{fig:ugr}(d)]. The two sides thus radiate with different, Janus-like polarization textures, which inversion maps onto each other; unlike Janus BICs~\cite{Kang2025,Zuo2025}, both keep a total charge of $+1$. Between its two C-points each channel is nearly dark, and their angular separation, $2\varphi$, measures the distance from a perfect UGR.

Equation~(\ref{eq:lock}) also shows how to reach a perfect UGR. Increasing $\Delta_t$ does not help, since to first order the background does not depend on the slide; complete one-sided radiation requires instead $\rbg = 0$ at the resonance wavelength~\cite{Zhou2016}. This single real condition can be met by tuning the common thickness of the two layers to a Fabry--P\'erot transmission maximum of the bilayer, which keeps inversion and the gap-confined mode. The two C-points of each channel then merge into a zero of radiation, the mechanism by which UGRs were obtained in Ref.~\cite{Yin2020}. For layers of $76.6\nm$, the asymmetry reaches $|F|_{\max} \ge 0.999$ at $\Delta_t = 30\nm$ and 0.996 at $\Delta_t = 60\nm$, an up/down power ratio above 500 (Sec.~S8 of the Supplemental Material~\cite{SM}).

\section{Discussion}
\label{sec:discussion}

Both gap geometries are compatible with established nanofabrication. The horizontal gap is defined by thin-film deposition rather than lithography: in an a-Si:H/spacer/a-Si:H stack patterned into pillars, a spacer grown by atomic-layer deposition gives sub-nanometer control of the gap, emitters such as a two-dimensional semiconductor can be placed on it before the top layer is grown, and the slide requires only a second, aligned lithography step, whose overlay error changes the emission angle and $Q$ but not the up-down contrast. The vertical gap is defined in a single lithography step, as in slotted quasi-BIC metasurfaces~\cite{Yang2022,Kalinic2023,Nousios2025}; slots of $\sim$10~nm are within reach of state-of-the-art processes~\cite{Albrechtsen2022,Ouyang2024}, whereas 1-nm vertical gaps should be regarded as an idealized limit. The two geometries address complementary emitters: the horizontal gap enhances $E_z$ and suits out-of-plane transition dipoles, whereas the vertical gap matches in-plane dipoles such as bright excitons in transition-metal dichalcogenides.

For emitters, the far-field properties computed here are angle resolved. For an emitter at the center of the horizontal gap, inversion balances the angle-integrated upward and downward power: emission is predominantly upward at $+k_{\mathrm{UGR}}$ and downward at $-k_{\mathrm{UGR}}$. In the vertical gap, an emitter on the $\sigma_x$ plane radiates opposite handedness at $\pm k_C$ with zero net helicity, whereas an emitter at one hot spot is not invariant under $\sigma_x$, so its net helicity need not vanish.

\section{Conclusion}
\label{sec:conclusion}

In summary, we have introduced gap-BICs in all-dielectric pillar metasurfaces. A gap cut symmetrically through each resonator extracts the modal energy from the high-index silicon and compresses it into a deep-subwavelength, low-index region, yielding a fivefold mode-volume reduction and a Purcell enhancement of about 270 for an idealized 1-nm gap while preserving the ultrahigh $Q$ at $\Gamma$, with a gap orientation that selects the confined mode. Breaking the symmetry of the gap then adds an in-plane dipole whose phase is locked by the remaining symmetry: in quadrature for the displaced vertical gap, which yields circularly polarized states and an accidental BIC pinned at $\Gamma$, and set by the background transmission for the horizontal gap with a slide, which yields quasi-unidirectional emission that becomes fully one-sided when the background reflection vanishes. Gap-BIC metasurfaces thus hold potential for enhanced light--matter interaction~\cite{Yuan2024} in nanoscale light sources~\cite{Kodigala2017,Ma2025}, sensing~\cite{Iwanaga2024,Rosas2025,Li2025,Ren2024}, nonlinear and active nanophotonics~\cite{Koshelev2019,Xie2023}, and compact photonic devices~\cite{Kupriianov2019}.

\begin{acknowledgments}
This work was supported by the National Research Foundation Singapore (NRF-F-CRP-2024-0009); the Agency for Science, Technology and Research (MTC Programmatic Fund, H25-MPG3469); and the Agence Nationale de la Recherche (ANR-22-CE24-0025, ANR-24-CE24-7616-01, ANR-25-CE24-4066, ANR-25-CE47-6432).
The authors declare no conflicts of interest.
\end{acknowledgments}

\section*{Data availability}
Data underlying the results presented in this paper are not publicly available at this time but may be obtained from the authors upon reasonable request.

\bibliography{refs}

\end{document}